\documentclass[sigconf]{acmart}

\copyrightyear{2027}
\acmYear{2027}
\setcopyright{cc}
\setcctype{by}
\acmConference[WSDM '27]{Proceedings of the Twentieth ACM International Conference on Web Search and Data Mining}{February 15--19, 2027}{Hong Kong, China}
\acmBooktitle{Proceedings of the Twentieth ACM International Conference on Web Search and Data Mining (WSDM '27), February 15--19, 2027, Hong Kong, China}
\acmDOI{10.1145/3862322.3863421}
\acmISBN{979-8-4007-3117-4/2027/02}
\usepackage{booktabs}
\usepackage{graphicx}
\usepackage{microtype}
\usepackage{multirow}
\usepackage{stfloats}
\usepackage{tcolorbox}
\usepackage{enumitem}
\usepackage{algorithm}
\usepackage{algpseudocode}

\newtcolorbox{remarkbox}[1][]{
  colback=black!2,
  colframe=black!25,
  colbacktitle=black!8,
  coltitle=black,
  fonttitle=\bfseries,
  title=Remark,
  boxrule=0.5pt,
  arc=1mm,
  left=5pt,
  right=5pt,
  top=4pt,
  bottom=4pt,
  before skip=6pt,
  after skip=6pt,
  #1
}

\newtheoremstyle{boldtheorem}
  {6pt}
  {6pt}
  {\itshape}
  {}
  {\bfseries}
  {.}
  {0.5em}
  {}
\theoremstyle{boldtheorem}

\title{LTV-GPT: A Generative Framework for Any-Horizon Customer Lifetime Value Prediction}

\author{Hongji Li}
\authornote{These authors contributed equally to this work.}
\orcid{0009-0005-7656-4333}
\affiliation{\institution{MBZUAI}\city{Abu Dhabi}\country{United Arab Emirates}}
\affiliation{\institution{Taobao \& Tmall Group of Alibaba}\city{Hangzhou}\country{China}}
\email{Hongji.Li@mbzuai.ac.ae}

\author{Haoran Bai}
\authornotemark[2]
\orcid{0009-0005-7359-6903}
\affiliation{\institution{Taobao \& Tmall Group of Alibaba}\city{Hangzhou}\country{China}}
\email{yangdu.bhr@alibaba-inc.com}

\author{Putian Zhao}
\orcid{0000-0001-9943-5159}
\affiliation{\institution{Taobao \& Tmall Group of Alibaba}\city{Hangzhou}\country{China}}
\email{zhaoputian.zpt@taobao.com}

\author{Chang-You Tai}
\orcid{0000-0003-3626-9012}
\affiliation{\institution{Taobao \& Tmall Group of Alibaba}\city{Hangzhou}\country{China}}
\email{taichang-yu.tcy@alibaba-inc.com}

\author{Huoyu Liu}
\authornote{Corresponding author: Huoyu Liu.}
\orcid{0000-0003-1841-5944}
\affiliation{\institution{Taobao \& Tmall Group of Alibaba}\city{Hangzhou}\country{China}}
\email{huoyu.lhy@taobao.com}

\author{Yue Hu}
\orcid{0009-0009-7800-2296}
\affiliation{\institution{Taobao \& Tmall Group of Alibaba}\city{Hangzhou}\country{China}}
\email{lingshu.hy@taobao.com}

\author{Junxiong Zhu}
\orcid{0009-0003-4350-5324}
\affiliation{\institution{Taobao \& Tmall Group of Alibaba}\city{Hangzhou}\country{China}}
\email{xike.zjx@taobao.com}

\renewcommand{\shortauthors}{Hongji Li et al.}

\begin{document}
\raggedbottom

\begin{abstract}
Customer lifetime value (LTV) is the total value a user generates throughout their relationship with a business. Most existing LTV methods directly regress cumulative value at predefined horizons, compressing the underlying daily value trajectory into endpoint targets. In contrast, the generative paradigm explicitly models the future value trajectory, enabling a single model to derive cumulative LTV at any horizon within the prediction window. However, this formulation introduces three challenges. First, token-based autoregressive generation requires discretizing continuous daily value, but the standard categorical loss ignores numerical distances between value bins. Second, teacher forcing creates exposure bias through a train--inference mismatch, while the zero-inflated and long-tailed value distribution amplifies the resulting error propagation. Third, pointwise daily objectives penalize small shifts in purchase timing even when the predicted and ground-truth trajectories have the same cumulative value. To address these challenges, we propose \textbf{LTV-GPT}. Order-preserving tokenization replaces categorical loss with ordinal boundary losses, so errors spanning more bins are penalized across more thresholds, while an in-bin offset recovers continuous-value precision. Distribution-aware reinforcement learning reduces exposure bias by optimizing model-generated trajectories with a reward that decouples zero occurrence from positive amount. Aggregated value generation supervises consecutive-day block totals, making the generator's supervised target invariant to purchase-timing shifts within each block. Experiments on a public benchmark and two industrial datasets show that LTV-GPT accurately matches aggregate LTV while achieving the best overall balance of user-level prediction accuracy and ranking performance among the evaluated methods.
\end{abstract}


\maketitle

\section{Introduction}
\label{sec:introduction}

\begin{figure}[t]
    \centering
    \includegraphics[width=\columnwidth]{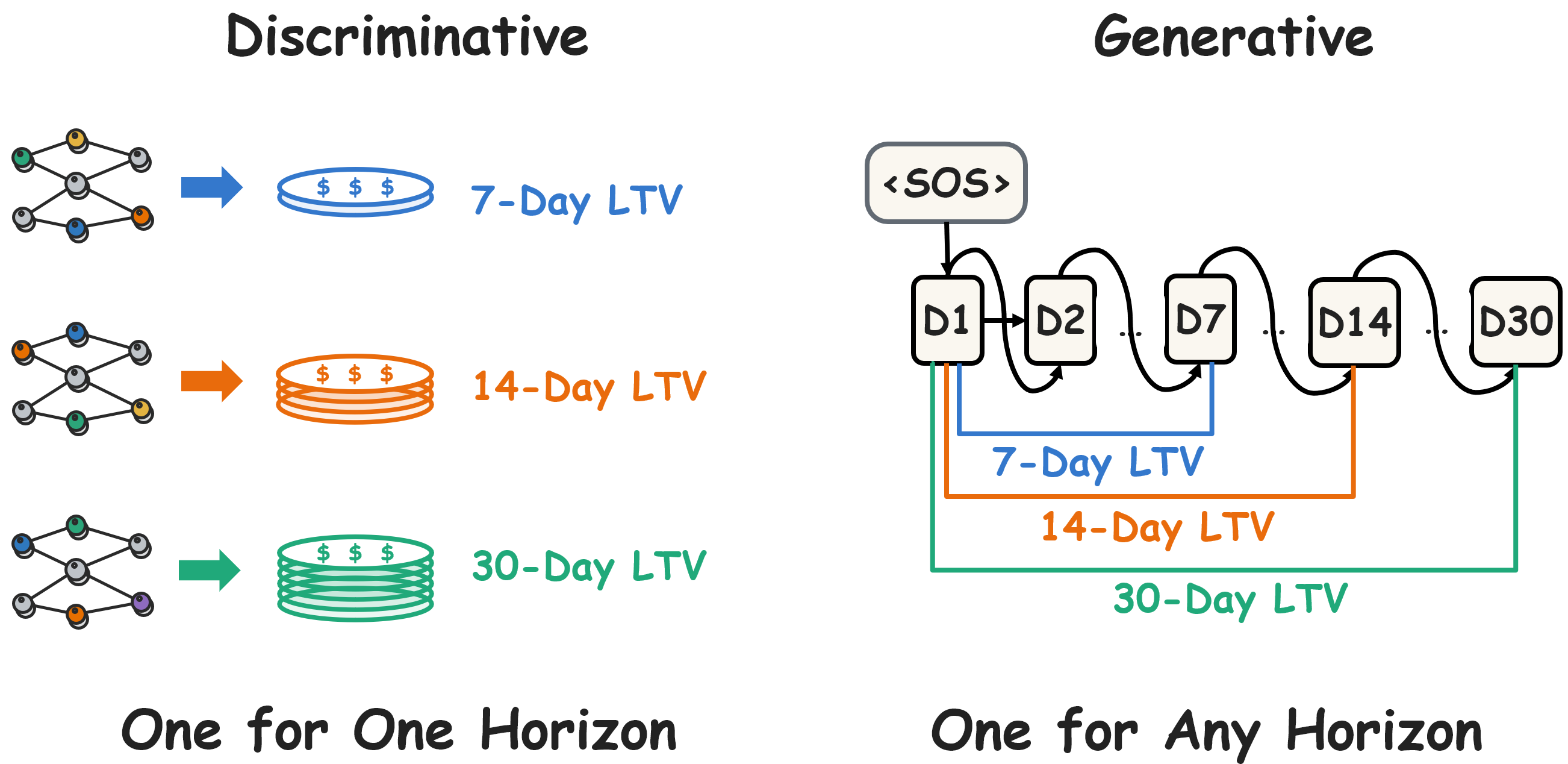}
    \vspace{-0.1in}
    \caption{\textbf{Discriminative vs. generative paradigms.} Discriminative methods directly regress cumulative LTV at predefined horizons. Generative methods autoregressively produce future daily values, whose prefix sums provide cumulative LTV at any horizon within the prediction window.}
    \Description{A comparison between discriminative LTV prediction at predefined horizons and a decoder-only model that generates a future value trajectory from which cumulative LTV is queried within the prediction window.}
    \label{fig:intro_paradigm}
    \vspace{-0.12in}
\end{figure}

Customer lifetime value (LTV) prediction estimates the cumulative value that a user will generate over a future period. Reliable estimates support user segmentation, advertising, and resource allocation, and have therefore become increasingly important to e-commerce and online service platforms. The task is challenging because purchase behavior evolves, while daily monetary value is zero-inflated and long-tailed: most user-day pairs have no purchase, whereas a small fraction contribute disproportionately large amounts. As shown in Figure~\ref{fig:intro_paradigm}, most existing LTV methods adopt a discriminative, endpoint-based formulation~\cite{chamberlain2017clv,xing2021reliable,weng2024optdist}. Given features extracted before a prediction cutoff, they directly regress the cumulative value at a predefined horizon, such as 7 or 30 days, compressing the underlying daily value trajectory into a single endpoint target. When several horizons are required, a common implementation trains a separate predictor or output head for each endpoint. This practice makes each horizon an isolated prediction task. Consequently, each new horizon requires additional training and maintenance, and independently produced estimates need not remain cumulatively consistent across horizons.

To move beyond isolated endpoint targets, we propose \textbf{LTV-GPT} with a decoder-only backbone, following prior autoregressive forecasting models~\cite{das2024timesfm}. It models the future value trajectory through autoregressive value-token generation. A single generated trajectory supports cumulative LTV queries at every integer horizon within a configured prediction window. This formulation discretizes continuous daily value into tokens, but a categorical loss treats value bins as unrelated classes and ignores the numerical distance between them. We therefore introduce order-preserving tokenization (OPT), which replaces categorical supervision with ordinal boundary losses: an error spanning more bins crosses more boundaries and incurs a larger penalty. An in-bin offset then recovers continuous-value precision within each bin.

Beyond value representation, teacher forcing creates exposure bias through a train--inference mismatch. Training conditions each prediction on ground-truth prefixes. At inference, the model instead conditions on its previous predictions. The zero-inflated, long-tailed value distribution amplifies the resulting error propagation: an incorrect decision about whether the daily value is zero, or a rare high-value error, can distort the subsequent daily value trajectory. To address this issue, we introduce \underline{D}istribution-\underline{A}ware \underline{R}einforcement \underline{L}earning (DARL), which optimizes model-generated trajectories with a reward that decouples zero occurrence from positive amount instead of conflating both signals in one monetary score.

Day-by-day generation is a natural implementation of autoregressive modeling. However, purchase activity on e-commerce platforms is typically bursty, with long inactive intervals punctuated by occasional transactions rather than purchases occurring every day. Under pointwise daily objectives, a slight displacement of a purchase event can therefore induce large stepwise errors even when the predicted and observed daily value trajectories have the same cumulative value. We introduce \underline{A}ggregated \underline{V}alue \underline{G}eneration (AVG), which supervises totals over consecutive-day blocks rather than each daily value. A purchase-timing shift within a block leaves its local block total, and therefore the generator's supervised training target, unchanged. These local block totals are distinct from cumulative horizon LTV: a block-aligned query sums generated block totals, whereas a lightweight temporal disaggregation head allocates the final generated block when a query ends inside it. AVG thereby reduces sensitivity to within-block purchase timing, while fewer autoregressive steps accelerate inference. Thus, \emph{any-horizon} denotes within-window queryability: aligned queries use direct block sums, while within-block queries use learned disaggregation.

Experiments on a public benchmark and two industrial datasets show that LTV-GPT accurately matches aggregate LTV. At the user level, it achieves the best overall balance of prediction accuracy and ranking performance among the evaluated methods across diverse horizons.

Our main contributions are summarized as follows:
\begin{itemize}[leftmargin=*,nosep]
    \item We formulate LTV prediction as generative modeling of the future value trajectory. Unlike direct regression at predefined horizons, one generated trajectory supports cumulative LTV queries at every horizon in the prediction window.
    \item We propose LTV-GPT, which combines OPT, DARL, and AVG on a standard decoder-only backbone to address numerical distances between value bins, exposure bias from the train--inference mismatch, and sensitivity to within-block purchase timing.
    \item Experiments on public and industrial datasets show accurate aggregate-LTV matching and the best overall balance of user-level prediction accuracy and ranking performance across diverse horizons.
\end{itemize}


\section{Related Work}
\label{sec:related_work}

\subsection{Lifetime Value Prediction}

Existing LTV research can be organized by how it represents the future prediction target. Early tree-based methods~\cite{vanderveld2016engagement,chen2016xgboost} relied on handcrafted behavioral features, while deep models~\cite{chamberlain2017clv,sifa2018freemium,chen2018videogame,xing2021reliable,zhao2023percltv,yang2023feature,zhou2024crossdomain} learned user representations and feature interactions from sparse histories. Both lines primarily predict cumulative value at a predefined endpoint. Later sequence and multi-horizon methods expose more structure in the future target~\cite{bauer2021seqclv,li2022billion,zhao2026htgnn,wan2026ttf}: SeqCLV predicts a future profit sequence with an encoder--decoder recurrent network, ODMN models ordered dependencies among time-span-specific LTV targets, HT-GNN uses task-adaptive towers for multiple horizons, and TTF forecasts channel-level LTV curves through a multi-tower architecture. These methods demonstrate the value of temporal and cross-horizon structure, but realize it through an encoder--decoder pipeline, horizon-specific targets, or task-specific towers. Following decoder-only forecasting architectures~\cite{das2024timesfm}, LTV-GPT instead represents user context and future value tokens in one causal sequence, so a single generated trajectory provides cumulative estimates through its prefixes without separate horizon heads or cross-attention.

Ordinal LTV methods model the numerical order of a scalar target. CC-OR-Net~\cite{zhao2026ccor} divides continuous LTV into ordered buckets and predicts whether it exceeds each bucket boundary, drawing on ordinal regression methods such as CORAL~\cite{cao2020coral} and CORN~\cite{shi2023corn}. In these methods, boundary prediction directly estimates an ordinal representation of cumulative LTV at a specified horizon. Our order-preserving tokenization instead uses boundary exceedance as the coarse stage of each generated value token and adds an in-bin offset to recover continuous precision; the resulting tokens are then composed autoregressively into a future trajectory.

Distributional LTV models address the zero-inflated and long-tailed structure of the cumulative target. ZILN~\cite{wang2019ziln} combines a point mass at zero with a log-normal positive component, MDAN~\cite{liu2024mdan} learns multiple adaptive distributions, and OptDist~\cite{weng2024optdist} selects a sample-specific distribution from candidate families~\cite{li2022billion,zhang2023expltv,xu2025hiltv}. These approaches improve the fit of the cumulative target distribution at a chosen endpoint, but do not model dependencies among future daily values or learn from trajectories conditioned on the model's own previous predictions. LTV-GPT therefore complements distributional endpoint modeling with order-preserving continuous-value generation and trajectory-level learning in a unified within-window formulation.

\subsection{Sequential Time-Series Forecasting}

Autoregressive generation provides a common interface for temporal data, but continuous observations require an explicit token representation. Discrete event sequences~\cite{du2016rmtpp,kang2018sasrec}, such as item identifiers or event types, can be generated directly as symbols. For continuous time series, Timer~\cite{liu2024timer} and TimesFM~\cite{das2024timesfm} predict future segments or patches, whereas Chronos~\cite{ansari2024chronos} quantizes scaled observations into a fixed vocabulary and TOTEM~\cite{talukder2024totem} learns recurring temporal tokens through vector quantization. These approaches establish flexible next-token forecasting, but do not target LTV.

Recent generative regression methods focus more directly on representing scalar continuous targets. GR~\cite{ma2026gr} maps watch time to a structured token sequence, GoR~\cite{ma2026gor} represents ordered values with ordinal segments, and RQ-Reg~\cite{cui2026rqreg} predicts coarse-to-fine residual quantization codes. Unlike these methods, which discretely generate a single continuous target, LTV-GPT generates a future value trajectory whose complete blocks and disaggregated block prefixes support cumulative queries throughout the prediction window.


\section{Method}
\label{sec:method}

\begin{figure*}[t]
    \centering
    \includegraphics[width=\textwidth]{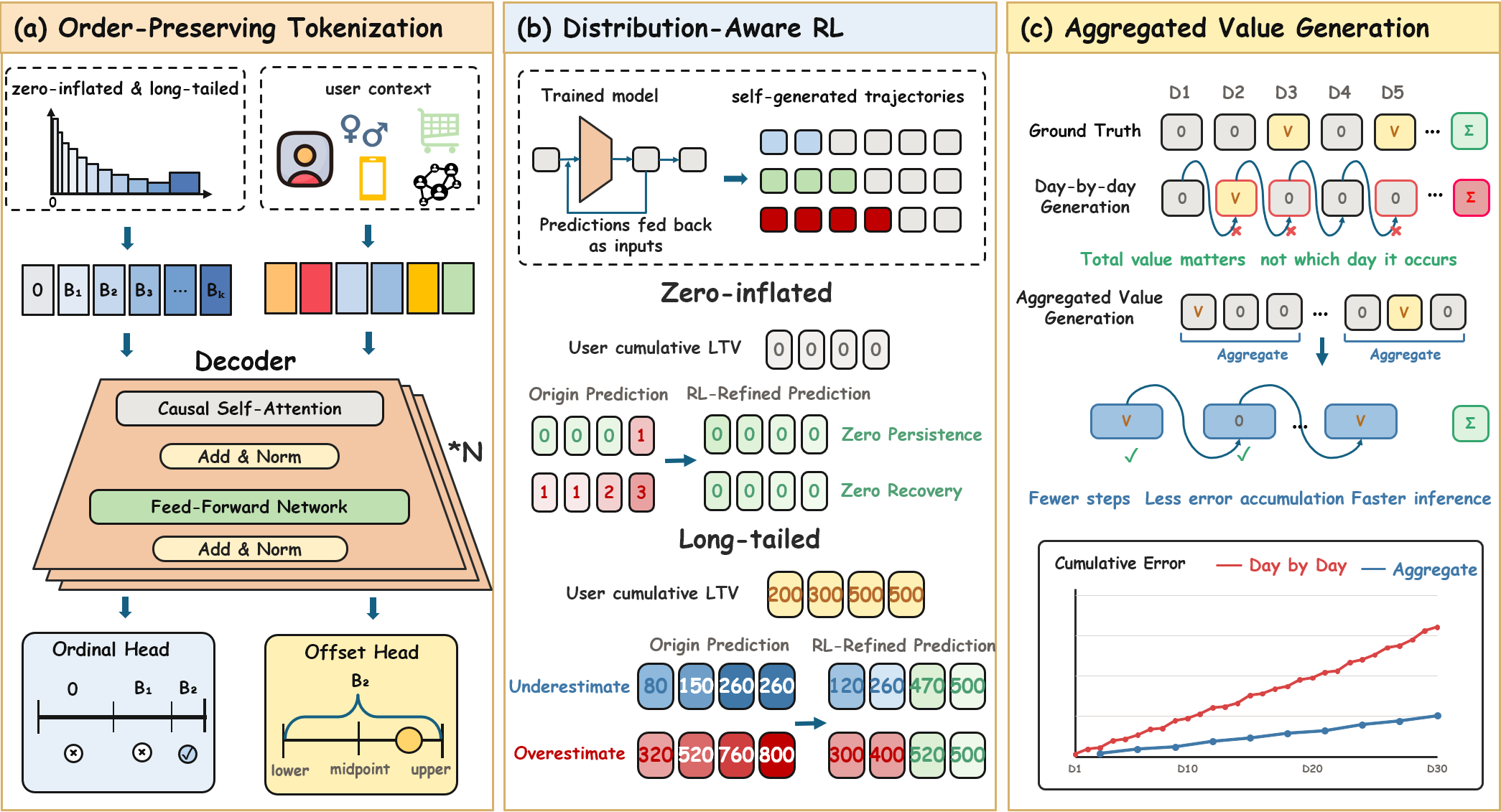}
    \vspace{-0.1in}
    \caption{\textbf{Overview of LTV-GPT.} (a) Order-preserving tokenization models ordered value bins and restores within-bin precision with an offset head. (b) Distribution-aware reinforcement learning optimizes self-generated trajectories under zero-inflated and long-tailed targets. (c) Aggregated value generation reduces the number of autoregressive steps and inference cost.}
    \Description{The LTV-GPT framework uses a decoder-only causal backbone together with order-preserving tokenization and ordinal and offset heads, distribution-aware reinforcement learning over self-generated trajectories, and aggregated value generation that replaces day-by-day decoding with fewer aggregated steps.}
    \label{fig:framework_overview}
    \vspace{-0.06in}
\end{figure*}

LTV-GPT adapts a causal decoder to LTV with ordinal tokens, trajectory-level training, and blockwise generation (Figure~\ref{fig:framework_overview}).

\subsection{Generative LTV Prediction}
\label{sec:generative_ltv}

\subsubsection{Problem Formulation}

Let $\mathbf z_i$ be user $i$'s prediction-time context and $y_i^t\geq0$ the observed value on future day $t$. Its $H$-day LTV is
\begin{equation}
    \ell_i(H)
    =
    \mathrm{LTV}_i(H)
    =
    \sum_{t=1}^{H}y_i^t.
    \label{eq:ltv_definition}
\end{equation}
A horizon-specific discriminative model predicts $\hat\ell_i(H)=f_{\phi_H}(\mathbf z_i)$ with horizon-specific parameters $\phi_H$, without conditioning on other predictions. Unlike prior coupled-horizon or sequence approaches (Sec.~\ref{sec:related_work}), we tokenize values: bins $\{B_k\}_{k=0}^{K-1}$ partition the nonnegative values and $s_i^t=\operatorname{tok}(y_i^t)=k$ iff $y_i^t\in B_k$, with $\mathcal V=\{0,\ldots,K-1\}$.
The alphabet $\Omega=\mathcal V\cup\mathcal C$ adds $\mathcal C=\{\langle\mathrm{SOS}\rangle,\langle\mathrm{PAD}\rangle\}$ to delimit prefixes and batch inputs. Control tokens have no monetary value.

The resulting future value sequence $s_i^{1:T}$ is modeled autoregressively as
\begin{equation}
    p_{\Theta}(s_i^{1:T}\mid\mathbf{z}_i)
    =
    \prod_{t=1}^{T}
    p_{\Theta}\!\left(
        s_i^t
        \mid
        s_i^{<t},\mathbf{z}_i,t
    \right).
    \label{eq:generative_ltv}
\end{equation}
For configurable maximum horizon $T$, any $H\leq T$ sums the first $H$ reconstructed days, or complete blocks and a disaggregated block prefix with AVG (Sec.~\ref{sec:aggregated_value_generation}). This is our meaning of \emph{any-horizon}.

\subsubsection{Decoder-Only Backbone}

Following TimesFM~\cite{das2024timesfm}, we use a causal Transformer. The projection $\psi$ maps embedded categorical fields and normalized numerical fields to a $d$-dimensional context token $\mathbf c_i$. A stack of masked multi-head self-attention and position-wise feed-forward layers processes context and values without an encoder or cross-attention.

We add positional embeddings to context, \texttt{<SOS>}, and value tokens. Training uses ground-truth $s_i^{1:T-1}$ and masks \texttt{<PAD>}; inference appends each prediction before the next step. Daily and AVG decoding emit $T$ and $M=\lceil T/L\rceil$ tokens, respectively.

The hidden state and generic token distribution are
\begin{equation}
    \mathbf{h}_i^t
    =
    \operatorname{Dec}_{\theta}\!\left(
        [\mathbf{c}_i;\mathbf{E}(\langle\mathrm{SOS}\rangle);\mathbf{E}(s_i^{<t})]
        +\mathbf{P}^{0:t}
    \right)_{t+1},
    \quad
    \boldsymbol{\pi}_i^t
    =\operatorname{Head}_{\phi}(\mathbf{h}_i^t).
    \label{eq:decoder}
\end{equation}
With $\Theta=(\psi,\theta,\phi)$, $\pi_{i,k}^t=p_\Theta(s_i^t=k\mid s_i^{<t},\mathbf z_i)$. The categorical teacher-forcing objective is
\begin{equation}
    \mathcal{L}_{\mathrm{AR}}
    =
    -\sum_{i=1}^{N}\sum_{t=1}^{T}
        \log p_{\Theta}\!\left(s_i^t\mid s_i^{<t},\mathbf{z}_i\right).
    \label{eq:daily_ar_loss}
\end{equation}
We keep the factorization but use the ordinal head and joint loss in Sec.~\ref{sec:tokenization}. Given $p_{i,k}^t=p_k(\mathbf h_i^t)$ from the generated prefix in Eq.~\eqref{eq:decoder}, the argmax token updates the prefix, while an offset-corrected expectation estimates value:
\begin{equation}
    \hat{y}_i^t=\sum_{k\in\mathcal V}p_{i,k}^{t}\mu_k(\mathbf{h}_i^t),
    \qquad
    \hat{\ell}_i(H)=\sum_{t=1}^{H}\hat{y}_i^t.
    \label{eq:daily_ar_inference}
\end{equation}
We call this \emph{greedy-context expectation decoding}: the argmax token updates the context, while the expectation gives the monetary estimate. This deterministic predictor is neither a policy sample nor an expectation under the full autoregressive distribution.
\subsection{Order-Preserving Tokenization}
\label{sec:tokenization}

Categorical token losses~\cite{brown2020gpt3} treat nearby and distant bin errors alike. More bins leave fewer examples per bin; fewer lose within-bin precision. We pair ordinal probabilities with an in-bin offset.

\subsubsection{Ordinal Token Distribution}

Let $Y$ be a daily or AVG block target (Sec.~\ref{sec:aggregated_value_generation}). Positive bins use training quantiles: $B_0=\{0\}$, $B_k=(b_{k-1},b_k]$ for $k=1,\ldots,K-2$, $B_{K-1}=(b_{K-2},+\infty)$, and $b_0=0$. Section~\ref{sec:bin_sensitivity} varies $K$. The head in Eq.~\eqref{eq:decoder} uses continuation logits $a_j(\mathbf h)$:
\begin{equation}
    \begin{aligned}
        S_k(\mathbf{h})
        &=\Pr(Y>b_k\mid\mathbf{h})
        =\prod_{j=0}^{k}\sigma(a_j(\mathbf{h})),\\
        p_k(\mathbf{h})
        &=S_{k-1}(\mathbf{h})-S_k(\mathbf{h}).
    \end{aligned}
    \label{eq:ordinal_token_probability}
\end{equation}
where $S_{-1}=1$ and $S_{K-1}=0$, so that $p_{K-1}=S_{K-2}$ for the open tail. The product guarantees monotonic boundary probabilities.

\subsubsection{Offset Learning}

A parallel head on $\mathbf h$ predicts normalized positions in finite nonzero bins $k=1,\ldots,K-2$, with $\ell_k=b_{k-1}$, $u_k=b_k$, and $w_k=u_k-\ell_k$:
\begin{equation}
    \begin{aligned}
        \delta(Y,k)&=2\frac{Y-\ell_k}{w_k}\in[0,2],
        &\hat{\delta}_k(\mathbf{h})&=2\sigma(g_k(\mathbf{h})).
    \end{aligned}
    \label{eq:offset_definition}
\end{equation}
Zero-initializing the last layer of $g_k$ predicts the midpoint $\hat\delta_k=1$ in every finite bin.

For the open tail, $s_{\mathrm{tail}}>0$ is a fixed scale estimated from training excesses $Y-b_{K-2}$. We predict an unbounded normalized excess:
\begin{equation}
    e_{\mathrm{tail}}(Y)=\frac{Y-b_{K-2}}{s_{\mathrm{tail}}},
    \qquad
    \hat e_{\mathrm{tail}}(\mathbf{h})
    =\operatorname{softplus}\!\left(g_{K-1}(\mathbf{h})\right).
    \label{eq:tail_offset}
\end{equation}
The tail has no target cap. The conditional reconstructions are
\begin{equation}
    \mu_k(\mathbf{h})=
    \begin{cases}
        0, & k=0,\\
        \ell_k+\dfrac{w_k}{2}\hat\delta_k(\mathbf{h}),
        & 1\leq k\leq K-2,\\
        b_{K-2}+s_{\mathrm{tail}}\hat e_{\mathrm{tail}}(\mathbf{h}),
        & k=K-1.
    \end{cases}
    \label{eq:token_reconstruction}
\end{equation}
At inference, the offset-corrected value is
\begin{equation}
    \hat{Y}_{\mathrm{off}}(\mathbf{h})
    =\sum_{k=0}^{K-1}p_k(\mathbf{h})\mu_k(\mathbf{h}).
    \label{eq:offset_reconstruction}
\end{equation}

\subsubsection{Training Objective}

With $o_k=\mathbb I[Y>b_k]$ and true bin $k^*$, we supervise every boundary and apply the offset loss only to the true nonzero bin:
\begin{equation}
    \begin{gathered}
        \ell_k^{\mathrm{ord}}
        =-o_k\log S_k(\mathbf{h})
        -(1-o_k)\log\!\left[1-S_k(\mathbf{h})\right],\\
        \mathcal{L}_{\mathrm{ord}}
        =\frac{1}{K-1}\sum_{k=0}^{K-2}\ell_k^{\mathrm{ord}},\\
        \begin{aligned}
        \mathcal{L}_{\mathrm{off}}
        ={}&\mathbb{I}[1\leq k^*\leq K-2]\,
        \left(\hat{\delta}_{k^*}(\mathbf{h})-\delta(Y,k^*)\right)^2\\
        &+\mathbb{I}[k^*=K-1]\,
        \left(\hat e_{\mathrm{tail}}(\mathbf{h})-e_{\mathrm{tail}}(Y)\right)^2,
        \end{aligned}\\
        \mathcal{L}_{\mathrm{final}}
        =\mathcal{L}_{\mathrm{ord}}
        +\mathcal{L}_{\mathrm{off}}.
    \end{gathered}
    \label{eq:training_objective}
\end{equation}
We average over valid teacher-forced sample--step pairs. Zeros contribute only $\mathcal L_{\mathrm{ord}}$.

\paragraph{Oracle reconstruction.}
If, on the generated-prefix inference states $\mathbf H_t$, the heads recover $p_k(\mathbf H_t)=\Pr(Y^t\in B_k\mid\mathbf H_t)$ and $\mu_k(\mathbf H_t)=\mathbb E[Y^t\mid Y^t\in B_k,\mathbf H_t]$, total expectation gives
\begin{equation}
\sum_k p_k(\mathbf H_t)\mu_k(\mathbf H_t)=\mathbb E[Y^t\mid\mathbf H_t].
\label{eq:oracle_reconstruction_main}
\end{equation}
\begingroup\setlength{\emergencystretch}{1em}
Conditioning again on any state-measurable subgroup gives subgroup-unbiased reconstruction. Summing preserves the property if that subgroup is measurable at every step; under AVG this covers complete blocks, not unaligned queries without an oracle allocator. Fixed bin representatives can introduce subgroup bias when within-bin subgroup means differ; individual bias terms can also cancel. These are sufficient oracle conditions, not guarantees of finite-sample training.
\par\endgroup

\subsection{Distribution-Aware Reinforcement Learning}
\label{sec:distribution_aware_rl}

Errors can compound when inference replaces ground-truth prefixes with generated ones. DARL trains on generated trajectories and separately scores zeros and positive amounts, which otherwise compete in one reward.

\subsubsection{Distribution-Aware Reward}
We represent the nonnegative target distribution at horizon $H$ with the hurdle factorization
$F_{i,H}=\pi_{i,H}^{0}\delta_0+(1-\pi_{i,H}^{0})F_{i,H}^{+}$, where $Y_{i,H}=\ell_i(H)$, $\pi_{i,H}^{0}=\Pr(Y_{i,H}=0)$, and $F_{i,H}^{+}$ conditions on $Y_{i,H}>0$. Let $\mathcal G_i=\{\hat{\mathbf s}_i^{(j)}\}_{j=1}^{J}$ contain $J\geq3$ trajectories with horizon values $\hat Y_{i,H}^{(j)}$. For $\zeta_{i,H}=\mathbb I[Y_{i,H}=0]$ and $\hat\zeta_{i,H}^{(j)}=\mathbb I[\hat Y_{i,H}^{(j)}=0]$, the occurrence score is
\begin{equation}
\begin{aligned}
S_{i,H}^{0}(\mathcal G_i)
=-&\frac{1}{J}\sum_j
\left|\hat\zeta_{i,H}^{(j)}-\zeta_{i,H}\right|\\
&+\frac{1}{2J(J-1)}\sum_{j\ne j'}
\left|\hat\zeta_{i,H}^{(j)}-\hat\zeta_{i,H}^{(j')}\right|.
\end{aligned}
\label{eq:zero_occurrence_score}
\end{equation}

For positive draws $\mathcal P_{i,H}=\{j:\hat Y_{i,H}^{(j)}>0\}$, let $J_{i,H}^+=|\mathcal P_{i,H}|$, $x=Y_{i,H}/s_H$, and $x_j=\hat Y_{i,H}^{(j)}/s_H$ for training-window scale $s_H$. For $0<q<1$, the conditional fractional energy score~\cite{gneiting2007strictly} is
\begin{equation}
\begin{aligned}
S_{i,H}^{+}(\mathcal G_i)
=-\mathbb I[Y_{i,H}>0]\Bigg[
&\frac{1}{J_{i,H}^+}\sum_{j\in\mathcal P_{i,H}}
\left|x_j-x\right|^q\\
-&\frac{1}{2J_{i,H}^+(J_{i,H}^+-1)}
\sum_{\substack{j,j'\in\mathcal P_{i,H}\\j\ne j'}}
\left|x_j-x_{j'}\right|^q
\Bigg].
\end{aligned}
\label{eq:positive_amount_score}
\end{equation}
The first term matches observed amounts; the pairwise correction discourages collapse. The sublinear power curbs extreme-value influence. We combine scores and assign leave-one-out credit:
\begin{equation}
\begin{aligned}
S_{i,H}^{\mathrm{DA}}(\mathcal G_i)
&=S_{i,H}^{0}(\mathcal G_i)+\lambda S_{i,H}^{+}(\mathcal G_i),\\
r_{i,H}^{(j)}
&=S_{i,H}^{\mathrm{DA}}(\mathcal G_i)
-S_{i,H}^{\mathrm{DA}}(\mathcal G_i\setminus\{\hat{\mathbf s}_i^{(j)}\}),
\end{aligned}
\qquad \lambda>0.
\label{eq:hurdle_energy_reward}
\end{equation}
Omit the pairwise term when $J_{i,H}^+<2$ and use only occurrence when $J_{i,H}^+=0$.

\subsubsection{Policy Optimization}
Starting from the supervised policy, we optimize on a later labeled pre-test window. Snapshot $\pi_{\mathrm{old}}$ samples full categorical trajectories without ground-truth prefixes, with $R=T$ daily or $R=M$ AVG actions. Let $\mathcal H_t$ contain the horizons action $t$ affects and $\bar r_{i,H}^{(j)}$ be its leave-one-out reward standardized over $J$ trajectories. Credit is
\begin{equation}
    A_{i,t}^{(j)}
    =\frac{\sum_{H\in\mathcal{H}_t}w_H\bar r_{i,H}^{(j)}}
    {\sum_{H\in\mathcal{H}_t}w_H}.
    \label{eq:horizon_aware_advantage}
\end{equation}
We optimize horizons jointly by clipped PPO~\cite{schulman2017ppo}. For sampled-token likelihood ratio $\rho_{i,t}^{(j)}$ of $\pi_\Theta$ to $\pi_{\mathrm{old}}$, set $\bar\rho_{i,t}^{(j)}=\operatorname{clip}(\rho_{i,t}^{(j)},1-\epsilon,1+\epsilon)$:
\begin{equation}
\begin{aligned}
\mathcal{L}_{\mathrm{DARL}}(\Theta)
=-\mathbb{E}\!\left[\frac{1}{J R}
\sum_{j=1}^{J}\sum_{t=1}^{R}\min\!\left(
\rho_{i,t}^{(j)}A_{i,t}^{(j)},
\bar\rho_{i,t}^{(j)}A_{i,t}^{(j)}
\right)\right].
\end{aligned}
\label{eq:rl_policy_objective}
\end{equation}
Refresh the snapshot each rollout round. Actions between adjacent horizons share cumulative return; Eq.~\eqref{eq:horizon_aware_advantage} adds no daily proxy. Training samples trajectories; deployment uses deterministic Eq.~\eqref{eq:daily_ar_inference}, whose transfer is tested in Sec.~\ref{sec:exposure_bias_comparison}.

\paragraph{Population scoring justification.}
Fix a state and horizon. Write $F=\pi_0\delta_0+(1-\pi_0)F_+$ and $G=\hat\pi_0\delta_0+(1-\hat\pi_0)G_+$. At fixed scale $s>0$, the ideal negative reward has risk
\begin{equation}
\begin{aligned}
\mathcal R_{\mathrm{DA}}(G;F)
={}&\mathbb E_F(\hat\pi_0-\mathbb I[Y=0])^2\\
&+\lambda(1-\pi_0)\mathcal R_q(G_+;F_+),
\end{aligned}
\label{eq:darl_population_risk}
\end{equation}
where $\mathcal R_q$ is the energy-score risk on positive values scaled by $s$. Assume $\lambda>0$, $0<q<2$, $\pi_0<1$, and finite $q$-th moments. The Brier risk equals $\pi_0(1-\pi_0)+(\hat\pi_0-\pi_0)^2$, while the excess energy-score risk is half the squared energy distance~\cite{gneiting2007strictly}. Thus
\begin{equation}
\begin{aligned}
&\mathcal R_{\mathrm{DA}}(G;F)-\mathcal R_{\mathrm{DA}}(F;F)\\
&\quad=(\hat\pi_0-\pi_0)^2+
\frac{\lambda(1-\pi_0)}{2}D_q^2(G_+,F_+)\geq0,
\end{aligned}
\label{eq:darl_excess_risk}
\end{equation}
with equality exactly when both hurdle components match. Here $D_q$ compares the scaled positive distributions. Finite-group fallbacks do not inherit strict propriety, and clipped PPO need not reach this minimizer. The result justifies the ideal population score, not finite-$J$ optimization or the deterministic deployed predictor.

\subsection{Aggregated Value Generation}
\label{sec:aggregated_value_generation}

\subsubsection{Aggregated Generation}

Daily objectives penalize shifts in sparse purchases even when cumulative value is unchanged. AVG generates totals of $L$ consecutive days. For maximum query $T$, it produces $M=\lceil T/L\rceil$ complete blocks through $\bar T=ML$, with $\mathcal I_m=\{(m-1)L+1,\ldots,mL\}$:
\begin{equation}
    \begin{aligned}
        v_i^m
        &=\sum_{t\in\mathcal I_m}y_i^t,
        &s_i^m&=\operatorname{tok}_L(v_i^m),\\
        p_{\Theta}(s_i^{1:M}\mid\mathbf{c}_i)
        &=\prod_{m=1}^{M}
        p_{\Theta}(s_i^m\mid s_i^{<m},\mathbf{c}_i).
    \end{aligned}
    \label{eq:aggregated_value_generation}
\end{equation}
Shifts preserving all block totals leave $v_i^m$, $s_i^m$, and the supervised generator loss unchanged, but can change within-block allocation.
The vocabulary $\operatorname{tok}_L$ uses training quantiles of $v_i^m$, not daily values. Small $L$ retains timing noise and more steps; excessive $L$ merges events and regimes. Moderate $L$ preserves evolution across blocks; $L=1$ recovers daily decoding. DARL uses $\hat Y_{i,H}^{(j)}=\sum_{m=1}^{H/L}\hat v_i^{(j),m}$ for aligned queries in Eq.~\eqref{eq:hurdle_energy_reward}; unaligned queries use the frozen allocator below.

\subsubsection{Temporal Disaggregation Head}

For within-block queries, a head with parameters $\omega$ adds $2.1\%$ to the model and allocates $\hat v_i^m$ using covariates $\mathbf u_i^t$, without another generator:
\begin{equation}
    a_i^t
    =g_{\omega}\!\left(\operatorname{sg}(\hat{v}_i^m),\mathbf{u}_i^t\right),
    \qquad
    \alpha_i^t
    =\frac{\exp(a_i^{t})}{\sum_{j\in\mathcal{I}_m}\exp(a_i^{j})},
    \qquad t\in\mathcal{I}_m,
    \label{eq:temporal_disaggregation_weights}
\end{equation}
Here $\operatorname{sg}$ stops gradients, $\mathbf u_i^t$ contains cutoff-available user context and deterministic calendar covariates, and softmax runs independently within each user--block pair. Daily reconstruction preserves the total:
\begin{equation}
    \tilde{y}_i^t
    =\operatorname{sg}(\hat{v}_i^m)\alpha_i^t,
    \qquad
    \sum_{t\in\mathcal{I}_m}\tilde{y}_i^t
    =\hat{v}_i^m.
    \label{eq:temporal_disaggregation_reconstruction}
\end{equation}
For $H\in\mathcal I_m$, DARL and inference both use $\hat\ell_i(H)=\sum_{r<m}\hat v_i^r+\sum_{t\in\mathcal I_m:t\leq H}\tilde y_i^t$. For $L=7$, $T=30$, we generate through D35: D30 includes D29--D30 of block five, not D31--D35.
For a positive training block, the target allocation is $\alpha_i^{t,*}=y_i^t/v_i^m$. We train the head by
\begin{equation}
    \mathcal L_{\mathrm{dis}}
    =-\sum_{i,m:v_i^m>0}\sum_{t\in\mathcal I_m}
    \alpha_i^{t,*}\log\alpha_i^t.
    \label{eq:disaggregation_loss}
\end{equation}
Zero blocks have no allocation loss. Stop-gradient prevents daily supervision from changing the block total. We train the head after supervised generator training and freeze it during DARL. Algorithm~\ref{alg:ltvgpt_training} summarizes the workflow.
\begin{algorithm}[H]
\caption{Training and inference of LTV-GPT}
\label{alg:ltvgpt_training}
\small
\begin{algorithmic}[1]
\Require Supervised data $\mathcal D_{\mathrm{sup}}$, recent labeled data $\mathcal D_{\mathrm{RL}}$, block length $L$, horizons $\mathcal H$, rollout count $J$
\Ensure Predictions $\{\hat{\ell}_i(H):H\in\mathcal H\}$
\Statex \textbf{Stage 1: Supervised training}
\State Form block targets $v_i^m=\sum_{t\in\mathcal I_m}y_i^t$ and their quantile vocabulary $\mathcal V_L$.
\State $\displaystyle \Theta_{\mathrm{sup}}\gets
\arg\min_\Theta\mathbb E_{\mathcal D_{\mathrm{sup}}}
\!\left[\sum_m\mathcal L_{\mathrm{final}}^{i,m}(\Theta)\right]$.
\State $\displaystyle \omega^*\gets\arg\min_\omega\mathcal L_{\mathrm{dis}}(\omega)$; freeze the disaggregation head $g_{\omega^*}$.
\Statex \textbf{Stage 2: DARL policy optimization}
\State $\Theta\gets\Theta_{\mathrm{sup}}$.
\Repeat
    \State $\pi_{\mathrm{old}}\gets\pi_\Theta$.
    \State Sample $J$ complete trajectories $\hat{\mathbf{s}}_i^{(j)}\sim\pi_{\mathrm{old}}$ from each $i\in\mathcal D_{\mathrm{RL}}$.
    \State Decode each sampled token as $\hat{v}_i^{(j),m}=\mu_{\hat{s}_i^{(j),m}}(\mathbf{h}_i^{(j),m})$.
    \State Obtain each $\hat{Y}_{i,H}^{(j)}$ by summing blocks before $H$ and applying frozen $g_{\omega^*}$ to the block containing $H$.
    \State Compute $S_{i,H}^{\mathrm{DA}}$, $r_{i,H}^{(j)}$, and $A_{i,t}^{(j)}$ using Eqs.~\eqref{eq:hurdle_energy_reward}--\eqref{eq:horizon_aware_advantage}.
    \State Train policy: $\Theta\gets\Theta-\eta\nabla_\Theta\mathcal L_{\mathrm{DARL}}(\Theta)$.
\Until{validation performance stops improving}
\Statex \textbf{Stage 3: Deterministic inference}
\State Generate $M=\lceil T/L\rceil$ tokens with $\hat{s}_i^m=\arg\max_k p_{i,k}^m$ and $\hat{v}_i^m=\sum_kp_{i,k}^m\mu_k(\mathbf{h}_i^m)$.
\State \Return every $\hat{\ell}_i(H)$ by the same complete-block sum and queried-block prefix allocation.
\end{algorithmic}
\end{algorithm}

\setcounter{table}{1}
\newcommand{\resultrow}[1]{%
    & #1
    & -- & -- & --
    & -- & -- & --
    & -- & -- & --
    & -- & -- & --
    & -- & -- & -- \\
}
\newcommand{\groupdivider}{%
    \noalign{\vskip -1pt}%
    \cmidrule(lr){2-17}%
    \noalign{\vskip -1pt}%
}
\newcommand{\best}[1]{\textbf{#1}}
\newcommand{\second}[1]{\underline{#1}}
\newcommand{\sigmark}{\textsuperscript{*}}

\begin{table*}[t]
    \centering
    \vspace{-0.1in}
\caption{Main results for multi-horizon LTV prediction. $\uparrow$ indicates that higher values are better, and $\downarrow$ indicates that lower values are better. Best mean results are bolded, and second-best mean results are underlined. An asterisk marks a statistically significant difference between LTV-GPT and the strongest competing baseline ($p<0.05$).}
    \label{tab:main_results}
    \vspace{-0.1in}
    \scriptsize
    \setlength{\tabcolsep}{2.2pt}
    \renewcommand{\arraystretch}{1.08}
    \resizebox{\textwidth}{!}{%
    \begin{tabular}{ll*{5}{ccc}}
        \toprule
        \multirow{2}{*}{Dataset} & \multirow{2}{*}{Model}
        & \multicolumn{3}{c}{$|\mathrm{PCOC}-1|$ $\downarrow$}
        & \multicolumn{3}{c}{NRMSE $\downarrow$}
        & \multicolumn{3}{c}{NMAE $\downarrow$}
        & \multicolumn{3}{c}{Norm-Gini $\uparrow$}
        & \multicolumn{3}{c}{Spearman $\rho$ $\uparrow$} \\
        \cmidrule(lr){3-5}
        \cmidrule(lr){6-8}
        \cmidrule(lr){9-11}
        \cmidrule(lr){12-14}
        \cmidrule(lr){15-17}
        & & D7 & D14 & D30
        & D7 & D14 & D30
        & D7 & D14 & D30
        & D7 & D14 & D30
        & D7 & D14 & D30 \\
        \midrule
        \multirow{14}{*}{Kaggle}
        & XGBoost [KDD16] & 0.169 & 0.310 & 0.740 & 23.10 & 24.97 & 31.73 & 0.896 & 0.829 & 1.089 & 0.720 & 0.810 & 0.847 & 0.566 & 0.700 & 0.764 \\
        & Two-stage [ACSW18] & \best{0.006} & 0.191 & 0.677 & 23.07 & 25.35 & 32.46 & 0.899 & 0.852 & 1.111 & 0.697 & 0.785 & 0.824 & 0.565 & 0.673 & 0.729 \\
        & CORAL [PRL20] & 0.212 & 0.068 & 0.209 & 21.97 & 21.94 & 20.30 & 0.698 & 0.591 & 0.683 & 0.718 & 0.813 & 0.849 & \best{0.572} & \best{0.705} & 0.767 \\
        \groupdivider
        & ZILN [arXiv19] & 0.716 & 0.518 & 1.489 & 136.80 & 79.76 & 106.41 & 1.244 & 0.879 & 1.780 & 0.555 & 0.532 & 0.727 & 0.530 & 0.603 & 0.717 \\
        & MDME [CIKM22] & 0.578 & 0.363 & 0.085 & 19.38 & 18.80 & 15.54 & 0.711 & \second{0.525} & \second{0.410} & 0.676 & 0.794 & 0.847 & 0.547 & 0.683 & 0.760 \\
        & MDAN [PAKDD24] & 0.581 & 0.415 & 0.218 & 21.92 & 21.97 & 20.06 & 0.739 & 0.579 & 0.467 & 0.684 & 0.772 & 0.845 & 0.558 & 0.688 & 0.758 \\
        & ExpLTV [CIKM23] & 0.387 & 0.476 & 0.403 & 112.55 & 47.26 & 19.41 & 1.227 & 0.861 & 0.605 & 0.686 & 0.776 & 0.809 & 0.557 & 0.664 & 0.712 \\
        & OptDist [CIKM24] & 0.253 & 0.196 & 0.065 & 21.99 & 21.96 & 20.29 & 0.699 & 0.550 & 0.489 & \second{0.722} & \second{0.816} & \second{0.856} & 0.561 & 0.702 & \second{0.769} \\
        & CC-OR-Net [WWW26] & 0.016 & 0.110 & \best{0.039} & 21.95 & 21.92 & 20.30 & 0.740 & 0.560 & 0.501 & 0.712 & 0.814 & 0.855 & 0.523 & 0.691 & 0.766 \\
        \groupdivider
        & Timer [ICML24] & 0.018 & \second{0.038} & 0.100 & 3.52 & 4.06 & 7.73 & \second{0.564} & \second{0.413} & \second{0.383} & 0.705 & 0.806 & 0.850 & 0.544 & 0.689 & 0.759 \\
        & TimesFM [ICML24] & 0.723 & 0.723 & 0.711 & \best{3.24} & \best{3.80} & \best{6.07} & 0.757 & 0.745 & 0.772 & 0.577 & 0.658 & 0.701 & 0.418 & 0.494 & 0.550 \\
        & GR [WWW26] & 0.367 & 0.115 & 0.106 & 21.91 & 21.27 & 19.91 & 0.727 & 0.648 & 0.649 & 0.615 & 0.793 & 0.826 & 0.522 & 0.667 & 0.752 \\
        & GoR [ICLR26] & 0.755 & 0.239 & \second{0.040} & 22.29 & 22.52 & 20.92 & 1.008 & 0.863 & 0.689 & 0.218 & 0.336 & 0.374 & 0.254 & 0.512 & 0.672 \\
        \groupdivider
        & LTV-GPT (Ours) & \second{0.009}\sigmark & \best{0.029}\sigmark & 0.091\sigmark & \second{3.46}\sigmark & \second{3.85}\sigmark & \second{6.40}\sigmark & \best{0.549}\sigmark & \best{0.406}\sigmark & \best{0.367}\sigmark & \best{0.728}\sigmark & \best{0.819}\sigmark & \best{0.859}\sigmark & \second{0.569}\sigmark & \best{0.705}\sigmark & \best{0.771}\sigmark \\
        \midrule
        \multirow{14}{*}{Industrial1}
        & XGBoost & 0.074 & 0.022 & 0.088 & 2.602 & 2.186 & 1.846 & 0.712 & 0.628 & 0.525 & 0.924 & 0.937 & \second{0.950} & 0.828 & \second{0.876} & 0.914 \\
        & Two-stage & 0.048 & 0.014 & 0.085 & 2.592 & 2.174 & 1.832 & 0.717 & 0.625 & 0.523 & 0.924 & 0.937 & \second{0.950} & 0.798 & 0.844 & 0.882 \\
        & CORAL & 0.056 & 0.015 & 0.070 & 2.616 & 2.212 & 1.871 & 0.705 & 0.624 & 0.520 & 0.923 & 0.936 & 0.949 & 0.804 & 0.848 & 0.884 \\
        \groupdivider
        & ZILN & 0.040 & 0.017 & 0.064 & \second{2.538} & \second{2.122} & \second{1.798} & 0.711 & 0.632 & 0.530 & \second{0.927} & \second{0.938} & \second{0.950} & 0.799 & 0.843 & 0.880 \\
        & MDME & 0.351 & 0.282 & 0.290 & 2.647 & 2.206 & 1.891 & \second{0.658} & \best{0.578} & \second{0.510} & 0.926 & \second{0.938} & \second{0.950} & 0.803 & 0.847 & 0.884 \\
        & MDAN & 0.394 & 0.355 & 0.381 & 2.760 & 2.338 & 2.064 & 0.673 & 0.593 & 0.543 & 0.925 & 0.937 & \second{0.950} & \best{0.835} & 0.848 & 0.884 \\
        & ExpLTV & 0.560 & 0.491 & 0.501 & 2.941 & 2.461 & 2.235 & 0.721 & 0.634 & 0.595 & 0.923 & 0.935 & 0.947 & 0.798 & 0.844 & 0.881 \\
        & OptDist & 0.026 & 0.057 & \second{0.031} & 2.554 & 2.151 & 1.836 & 0.718 & 0.648 & 0.540 & 0.926 & 0.937 & 0.949 & 0.798 & 0.844 & 0.880 \\
        & CC-OR-Net & 0.271 & 0.266 & 0.066 & 2.568 & 2.175 & 1.845 & 0.843 & 0.748 & 0.595 & 0.924 & 0.936 & 0.948 & 0.794 & 0.840 & 0.877 \\
        \groupdivider
        & Timer & \second{0.024} & 0.017 & 0.091 & 2.683 & 2.342 & 1.962 & 0.751 & 0.662 & 0.539 & 0.911 & 0.927 & 0.944 & 0.822 & 0.872 & 0.913 \\
        & TimesFM & 0.698 & 0.696 & 0.736 & 2.979 & 2.646 & 2.530 & 0.760 & 0.739 & 0.757 & 0.876 & 0.891 & 0.901 & 0.705 & 0.749 & 0.743 \\
        & GR & 0.659 & \second{0.009} & 0.895 & 18.620 & 7.770 & 20.100 & 1.398 & 0.793 & 1.469 & 0.849 & 0.903 & 0.925 & 0.799 & 0.870 & \best{0.921} \\
        & GoR & 0.494 & 0.314 & 0.146 & 10.010 & 2.310 & 19.470 & 0.770 & 0.661 & 0.576 & 0.539 & 0.705 & 0.846 & 0.488 & 0.612 & 0.746 \\
        \groupdivider
        & LTV-GPT (Ours) & \best{0.018}\sigmark & \best{0.006}\sigmark & \best{0.015}\sigmark & \best{2.213}\sigmark & \best{1.954}\sigmark & \best{1.674}\sigmark & \best{0.650}\sigmark & \second{0.583}\sigmark & \best{0.505}\sigmark & \best{0.933}\sigmark & \best{0.944}\sigmark & \best{0.952}\sigmark & \second{0.830}\sigmark & \best{0.877}\sigmark & \second{0.917}\sigmark \\
        \midrule
        \multirow{14}{*}{Industrial2}
        & XGBoost & 0.040 & 0.054 & 0.062 & 4.385 & 2.502 & 2.028 & 0.673 & 0.586 & 0.487 & 0.686 & \second{0.727} & 0.759 & 0.632 & 0.685 & 0.734 \\
        & Two-stage & 0.275 & 0.077 & 0.085 & 2.398 & 2.297 & 1.768 & 0.646 & 0.569 & 0.483 & 0.666 & 0.717 & 0.757 & 0.615 & 0.677 & 0.735 \\
        & CORAL & 0.036 & 0.080 & 0.058 & 1.277 & 1.104 & 0.912 & 0.665 & 0.598 & 0.487 & 0.686 & 0.725 & 0.750 & \second{0.635} & \second{0.687} & 0.730 \\
        \groupdivider
        & ZILN & 0.157 & 0.257 & 0.163 & \second{1.267} & 1.143 & 0.909 & 0.689 & 0.641 & 0.532 & 0.564 & 0.485 & 0.647 & 0.614 & 0.605 & 0.689 \\
        & MDME & 0.320 & 0.262 & 0.296 & 1.345 & 1.126 & 0.978 & \best{0.630} & \best{0.548} & 0.492 & 0.687 & 0.724 & 0.753 & 0.634 & 0.685 & 0.731 \\
        & MDAN & 0.114 & 0.144 & 0.428 & 1.316 & 1.218 & 1.204 & 0.647 & 0.579 & 0.594 & \second{0.690} & 0.712 & 0.553 & 0.632 & 0.683 & 0.675 \\
        & ExpLTV & 0.547 & 0.430 & 0.421 & 1.524 & 1.327 & 6.082 & 0.683 & 0.589 & 0.566 & 0.674 & 0.714 & 0.740 & 0.627 & 0.678 & 0.724 \\
        & OptDist & 0.107 & \second{0.020} & 0.087 & 1.282 & \second{1.090} & \second{0.903} & 0.701 & 0.579 & \second{0.482} & 0.687 & 0.726 & 0.753 & 0.630 & 0.683 & 0.727 \\
        & CC-OR-Net & 0.178 & 0.134 & 0.018 & 1.275 & 1.097 & 0.914 & 0.733 & 0.618 & 0.503 & 0.684 & 0.724 & 0.749 & 0.619 & 0.677 & 0.718 \\
        \groupdivider
        & Timer & \second{0.030} & 0.039 & 0.083 & 1.390 & 1.298 & 1.093 & 0.695 & 0.607 & 0.489 & 0.642 & 0.698 & 0.744 & 0.585 & 0.655 & 0.721 \\
        & TimesFM & 0.701 & 0.698 & 0.743 & 1.510 & 1.364 & 1.238 & 0.754 & 0.730 & 0.755 & 0.644 & 0.677 & 0.692 & 0.610 & 0.649 & 0.673 \\
        & GR & 0.045 & 0.085 & 0.150 & 3.090 & 1.970 & 3.020 & 0.784 & 0.632 & 0.549 & 0.632 & 0.668 & 0.698 & 0.611 & 0.659 & 0.707 \\
        & GoR & 0.251 & 0.050 & \second{0.010} & 1.350 & 1.100 & 0.910 & 0.732 & 0.595 & 0.520 & 0.567 & 0.712 & \second{0.760} & 0.495 & 0.677 & \second{0.740} \\
        \groupdivider
        & LTV-GPT (Ours) & \best{0.015}\sigmark & \best{0.019}\sigmark & \best{0.006}\sigmark & \best{1.232}\sigmark & \best{1.054}\sigmark & \best{0.870}\sigmark & \second{0.638}\sigmark & \second{0.565}\sigmark & \best{0.470}\sigmark & \best{0.703}\sigmark & \best{0.741}\sigmark & \best{0.766}\sigmark & \best{0.652}\sigmark & \best{0.703}\sigmark & \best{0.742}\sigmark \\
        \bottomrule
    \end{tabular}%
    }
\end{table*}
\setcounter{table}{2}
\begin{table*}[t]
    \centering
    
    \caption{\textbf{Ablation study on Industrial1 across three prediction horizons.} An asterisk marks a statistically significant difference between LTV-GPT and each ablated variant ($p<0.05$).}
    \vspace{-0.1in}
    \label{tab:component_ablation}
    \scriptsize
    \setlength{\tabcolsep}{2.2pt}
    \renewcommand{\arraystretch}{1.08}
    \resizebox{\textwidth}{!}{%
    \begin{tabular}{l*{5}{ccc}}
        \toprule
        \multirow{2}{*}{Variant}
        & \multicolumn{3}{c}{$|\mathrm{PCOC}-1|\downarrow$}
        & \multicolumn{3}{c}{NRMSE$\downarrow$}
        & \multicolumn{3}{c}{NMAE$\downarrow$}
        & \multicolumn{3}{c}{Norm-Gini$\uparrow$}
        & \multicolumn{3}{c}{Spearman $\rho\uparrow$} \\
        \cmidrule(lr){2-4}\cmidrule(lr){5-7}\cmidrule(lr){8-10}\cmidrule(lr){11-13}\cmidrule(lr){14-16}
        & D7 & D14 & D30
        & D7 & D14 & D30
        & D7 & D14 & D30
        & D7 & D14 & D30
        & D7 & D14 & D30 \\
        \midrule
        w/o OPT
        & 0.060 & 0.052 & 0.066
        & 2.750 & 2.510 & 2.290
        & 0.770 & 0.710 & 0.650
        & 0.885 & 0.892 & 0.895
        & 0.775 & 0.816 & 0.842 \\
        w/o Offset
        & 0.043 & 0.034 & 0.047
        & 2.540 & 2.290 & 2.090
        & 0.725 & 0.665 & 0.600
        & 0.905 & 0.915 & 0.918
        & 0.800 & 0.842 & 0.870 \\
        w/o DARL
        & 0.026 & 0.020 & 0.034
        & 2.380 & 2.170 & 2.020
        & 0.690 & 0.630 & 0.575
        & 0.921 & 0.932 & 0.938
        & 0.813 & 0.861 & 0.892 \\
        w/o AVG
        & \textbf{0.017} & \second{0.008} & \textbf{0.014}
        & \second{2.225} & \textbf{1.945} & \second{1.685}
        & \textbf{0.648} & \second{0.588} & \second{0.508}
        & \second{0.929} & \second{0.940} & \second{0.948}
        & \second{0.826} & \second{0.872} & \second{0.911} \\
        \textbf{LTV-GPT}
        & \second{0.018}\sigmark & \textbf{0.006}\sigmark & \second{0.015}\sigmark
        & \textbf{2.213}\sigmark & \second{1.954}\sigmark & \textbf{1.674}\sigmark
        & \second{0.650}\sigmark & \textbf{0.583}\sigmark & \textbf{0.505}\sigmark
        & \textbf{0.933}\sigmark & \textbf{0.944}\sigmark & \textbf{0.952}\sigmark
        & \textbf{0.830}\sigmark & \textbf{0.877}\sigmark & \textbf{0.917}\sigmark \\
        \bottomrule
    \end{tabular}%
    }
\end{table*}

\setcounter{table}{0}

\section{Experiments}
\label{sec:experiments}

\subsection{Experimental Setup}
\label{sec:setup}

\subsubsection{Dataset Description}
\begingroup\setlength{\emergencystretch}{1em}
We evaluate 308,217 Kaggle users~\cite{kaggle_avs} and two anonymized Taobao cohorts of 4.3M and 100,000 users (Table~\ref{tab:dataset_stats}). Each user contributes a 365-day context and a 30-day test window; D7, D14, and D30 use its prefixes. Training, validation, and test targets are chronological and non-overlapping across splits. Token boundaries, scaling, and feature transformations fit training data only; missing transactions count as zero. Kaggle uses context $[0,365)$ and test $[365,395)$ after dropping nonpositive transactions. Industrial1 uses 12 training anchors (validation/test anchors 754/784); Industrial2 uses sliding windows.
\par\endgroup

\begin{table}[H]
    \centering
    
    \caption{Dataset statistics. Ind. 1 and Ind. 2 denote Industrial1 and Industrial2.}
    \vspace{-0.1in}
    \label{tab:dataset_stats}
    \small
    \setlength{\tabcolsep}{1.5pt}
    \begin{tabular}{lccc}
        \toprule
        Characteristic & Kaggle & Ind. 1 & Ind. 2 \\
        \midrule
        Dataset Size & 158M records & 3.50B records & 81.7M records \\
        Zero-Value Ratio & 83.56\% & 82.10\% & 35.13\% \\
        \bottomrule
    \end{tabular}
\end{table}
\setcounter{table}{2}

\subsubsection{Evaluation Metrics}
Across all test users (including zero-LTV users), $|\mathrm{PCOC}-1|$ compares predicted with observed totals as an absolute deviation from a ratio of one. NRMSE and NMAE divide original-scale RMSE and MAE by the same observed mean per dataset--horizon pair; NRMSE is more sensitive to large errors. Norm-Gini divides prediction-ordered Gini by ideal Gini; Spearman's $\rho$ uses average ranks for ties. The exposure-bias study also reports unnormalized MAE. Tables report means of three seeds; significance uses two-sided paired $t$-tests ($p<0.05$) across matched seeds against the strongest baseline per setting or the ablated variant.

\subsubsection{Baseline Methods}
\begingroup\setlength{\emergencystretch}{1em}
Endpoint baselines train separately per horizon: XGBoost \cite{chen2016xgboost}, Two-stage \cite{drachen2018or}, CORAL \cite{cao2020coral}, ZILN \cite{wang2019ziln}, MDME \cite{li2022billion}, MDAN \cite{liu2024mdan}, ExpLTV \cite{zhang2023expltv}, OptDist \cite{weng2024optdist}, and CC-OR-Net \cite{zhao2026ccor}. GR \cite{ma2026gr} and GoR \cite{ma2026gor} retain their native label sequences. Timer \cite{liu2024timer} and TimesFM \cite{das2024timesfm} fine-tune pretrained 84M and 500M checkpoints per dataset and sum daily forecast prefixes. All methods share cohorts, cutoffs, anchors and source fields, but keep their native objectives and temporal or deterministic tabular views. Validation alone selects checkpoints and hyperparameters.
\par\endgroup
 
\noindent\textbf{Training.} The default causal Transformer has 3.4M parameters, 10 bins and $L=3$ ($T=30$). Supervised training uses up to 30 epochs, initial LR $8\times10^{-4}$, 1,024 samples per GPU, and validation patience 10. DARL uses the latest labeled training window, not validation/test outcomes: $J=8$ full categorical rollouts with offset-corrected sampled values; equal D7/D14/D30 weights; $q=0.5$, $\lambda=1$, and training mean positive LTV as $s_H$. PPO uses $\epsilon=0.2$, 10 Adam epochs per rollout batch, LR $3\times10^{-4}$, and 64-trajectory minibatches. The disaggregation head is trained after supervised policy training and frozen for DARL. Experiments use two 192 GB GPUs.

\noindent\textbf{Feature access and preprocessing.} Each industrial daily record contains value and 14 anonymized behavior channels; seven deterministic calendar variables come from its timestamp. Behavior semantics are commercially confidential, but dimensions and access are identical across methods. Numerical sequence covariates use training-window means and variances. The feature-based view uses deterministic pre-cutoff summaries (including Kaggle recency, frequency, and monetary statistics); its neural baselines retain original-scale continuous inputs and use eight-dimensional categorical embeddings. AVG re-estimates quantiles for each block length, completes the final training block through $L\lceil T/L\rceil$, and never observes post-cutoff outcomes at inference. Reconstruction and evaluation do not clip validation/test targets. Industrial1's 12 anchors yield 51.6M training windows.

\noindent\textbf{Selected baseline settings.} Feature-based neural baselines use Adam at $10^{-3}$ with no weight decay. XGBoost uses depth 6, LR 0.1, up to 1,000 rounds and patience 30; Two-stage uses depth 6 and 500 rounds. CORAL and CC-OR-Net use 256--128--64 MLPs and 64 bins (four attention heads for CC-OR-Net). ZILN uses 128--64--32, batch 4,096 and patience 10. MDME/MDAN use 256--128--64 with ten candidate distributions/five components. ExpLTV uses four 128-wide experts, four towers and a 90th-percentile whale threshold. OptDist uses four distributions, a 64--32--32 trunk/gate, Gumbel temperature 1, batch 2,048 and patience 15. Timer and TimesFM initialize from \path{thuml/timer-base-84m} and \path{google/timesfm-2.0-500m}; each is fine-tuned once per dataset, not per horizon. All methods share one original-scale evaluator; parameter matching varies hidden dimensions only.

\begin{figure*}[!b]
    \centering
    \includegraphics[width=\textwidth]{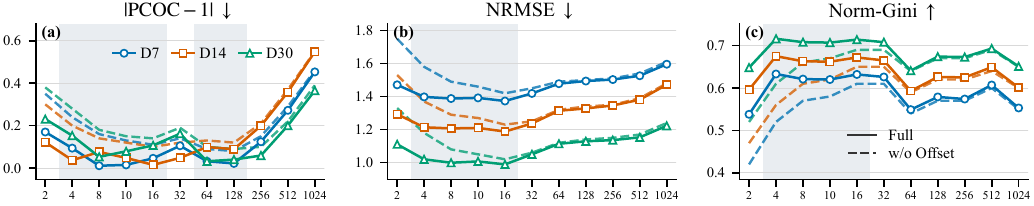}
    \vspace{-0.1in}
    \caption{\textbf{Tokenizer bin-size sensitivity.} Solid and dashed lines show results with and without the offset head.}
    \Description{Performance curves across tokenizer bin counts, comparing models with and without an in-bin offset head.}
\label{fig:bin_ablation}
\end{figure*}

\subsection{Main Results}

A single generated trajectory yields small calibration errors at D7, D14, and D30 (Table~\ref{tab:main_results}). LTV-GPT also balances NRMSE/NMAE with both ranking metrics, with the clearest ranking gains on industrial data. Relative to generative regression and fine-tuned time-series models, the more consistent calibration, accuracy, and ranking support modeling monetary order and training on generated trajectories.

\subsection{Ablation Study}
\label{sec:component_ablation}

\subsubsection{Overall Component Contributions}

On Industrial1, replacing OPT with softmax or offsets with bin representatives degrades results, supporting their complementary roles (Table~\ref{tab:component_ablation}). Dropping DARL affects longer horizons more. AVG improves both ranking metrics at all horizons relative to daily generation; calibration and pointwise errors stay close and sometimes favor daily generation. With $L=3$, D7/D14 use disaggregation and D30 is aligned.

\setcounter{table}{3}
\begin{table}[ht]
    \centering

    \caption{Exposure-bias mitigation at D30. $G_{30}$ measures degradation from oracle-prefix to generated-prefix decoding.}
    \vspace{-0.1in}
    \label{tab:exposure_bias_comparison}
    \scriptsize
    \setlength{\tabcolsep}{2.2pt}
    \resizebox{\columnwidth}{!}{%
    \begin{tabular}{lcccccc}
        \toprule
        Method & $G_{30}\downarrow$ & $|\mathrm{PCOC}-1|\downarrow$ & NMAE$\downarrow$ & MAE$\downarrow$ & Norm-Gini$\uparrow$ & $\rho\uparrow$ \\
        \midrule
        Teacher Forcing & 0.250 & 0.078 & 0.526 & 11.07 & 0.722 & 0.701 \\
        Scheduled Sampling & 0.261 & \underline{0.030} & 0.536 & 11.29 & 0.720 & 0.699 \\
        CLEM & 0.257 & 0.041 & 0.538 & 11.32 & 0.722 & 0.701 \\
        Amount-Direct RL & \underline{0.246} & 0.200 & \underline{0.515} & \underline{10.84} & \underline{0.732} & \underline{0.717} \\
        DARL (Ours) & \textbf{0.219} & \textbf{0.008} & \textbf{0.501} & \textbf{10.55} & \textbf{0.742} & \textbf{0.723} \\
        \bottomrule
    \end{tabular}
    }
\end{table}
\subsubsection{Distribution-Aware Reinforcement Learning}
\label{sec:exposure_bias_comparison}

We hold backbone, tokenizer, AVG, and deterministic inference fixed. Scheduled Sampling~\cite{bengio2015scheduled} and CLEM~\cite{ma2026gr} expose the model to generated context; CLEM mixes embeddings. Amount-Direct RL uses a unified monetary reward. The D30 generation gap is the NMAE increase from oracle to generated prefixes.

Scheduled Sampling and CLEM slightly increase the teacher-forcing gap (0.250); Amount-Direct RL reduces it to 0.246 but has 0.200 calibration deviation. DARL has the smallest gap (0.219), lowest pointwise errors and best ranking here, supporting separation of zero occurrence and positive amount (Table~\ref{tab:exposure_bias_comparison}).

\subsubsection{Order-Preserving Tokenization}
\label{sec:bin_sensitivity}

From 2 to 1,024 bins, more bins initially improve resolution but eventually thin long-tail samples. Offsets help most with compact vocabularies by recovering within-bin variation (Figure~\ref{fig:bin_ablation}).

\subsubsection{Aggregated Value Generation}
\label{sec:window_sensitivity}

\begin{figure*}[!t]
    \centering
    \includegraphics[width=0.97\textwidth]{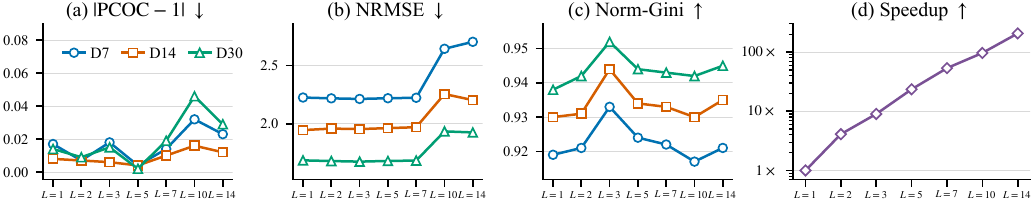}
    \vspace{-0.1in}
    \caption{\textbf{Block-length sensitivity.} Inference speedup is measured relative to day-by-day generation ($L=1$).}
    \Description{Prediction metrics and inference speedup for different consecutive-day block lengths.}
\label{fig:window_ablation}
    \vspace{-0.12in}
\end{figure*}

Larger blocks accelerate inference and preserve calibration and ranking at moderate $L$, at a potential pointwise-accuracy cost (Figure~\ref{fig:window_ablation}). D7 is aligned at $L\in\{1,7\}$, and D30 when $L$ divides 30; other queries use disaggregation. At $L=3$, D30 needs 10 rather than 30 steps. These end-to-end results characterize the accuracy--robustness--efficiency trade-off.

\section{Further Analysis}
\label{sec:analysis}

\subsection{Parameter-Matched Comparison}
\label{sec:parameter_matched}

\begin{figure}[ht]
    \centering
    \includegraphics[width=0.92\columnwidth]{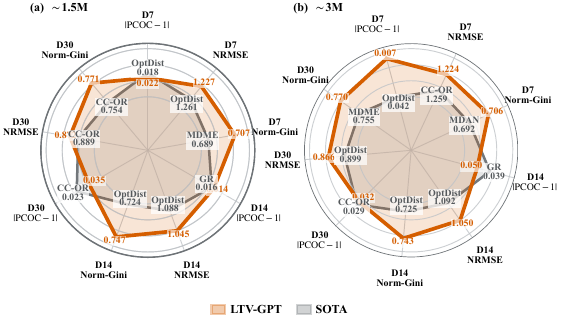}
    \vspace{-0.1in}
    \caption{\textbf{Parameter-matched comparison on Industrial2.} Each spoke uses LTV-GPT and SOTA baseline; larger radii are better.}
    \Description{Radar plots compare LTV-GPT with the strongest baseline for each metric at matched parameter budgets on Industrial2.}
\label{fig:parameter_matched}
\end{figure}

We retrain all methods on Industrial2 at matched budgets of approximately 1.5M and 3M parameters. For each budget, horizon, and metric, Figure~\ref{fig:parameter_matched} compares the best LTV-GPT configuration with the strongest non-LTV-GPT result. The reference is selected independently for each spoke, so the strongest baseline may differ across metrics.

\begingroup\setlength{\emergencystretch}{1em}
Across both budgets and three horizons, LTV-GPT lowers NRMSE by 0.017--0.043 and raises Norm-Gini by 0.014--0.023 in all 12 comparisons. The accuracy and ranking gains hold at both parameter budgets. Calibration is more sensitive to the setting: LTV-GPT obtains the lowest $|\mathrm{PCOC}-1|$ in two of six settings and stays close to the reference elsewhere.
\par\endgroup

\begin{figure}[H]
    \centering
    \includegraphics[width=\columnwidth,height=1.56in,keepaspectratio]{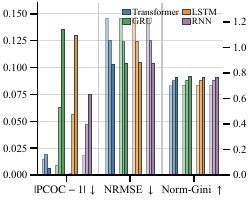}
    \par\smallskip\textbf{(a)}
    \par\medskip
    \includegraphics[width=\columnwidth,height=1.56in,keepaspectratio]{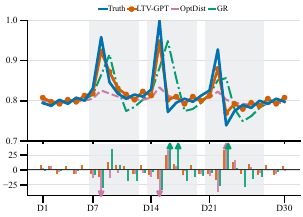}
    \par\smallskip\textbf{(b)}
    \caption{Industrial2 backbone comparison (a) and normalized daily means with signed deviations on Industrial1 (b).}
    \Description{Panel a compares autoregressive backbone architectures on Industrial2. Panel b compares normalized predicted and observed daily means and their signed deviations on Industrial1.}
\label{fig:decoder_temporal}
\end{figure}

\begin{samepage}
\subsection{Autoregressive Backbone Architecture}
\label{sec:decoder_analysis}

To test dependence on the Transformer, we hold the remaining configuration and capacity fixed on Industrial2 and vary the causal backbone among Transformer, vanilla RNN, GRU, and LSTM (Figure~\ref{fig:decoder_temporal}(a)). All four achieve comparable accuracy and ranking, showing that the design works with both self-attention and recurrent backbones in this setting. The Transformer gives the best overall balance of calibration, pointwise accuracy, and ranking and remains our default.

\par\end{samepage}

\begin{samepage}
\subsection{Case Study}
\label{sec:temporal_tracking}

Figure~\ref{fig:decoder_temporal}(b) compares population-mean daily values over a selected 30-day burst interval for all Industrial1 test users. The upper panel uses a shared affine anonymization, and the lower panel reports signed deviations relative to unscaled observed daily means. The upper-panel scale maps the observed non-burst median to 0.8 and the observed maximum to 1.0. The signed differences below are percentages relative to the original observed daily mean. OptDist and GR use the same test users, cutoff, and pre-cutoff features. LTV-GPT reconstructs daily values from AVG blocks through temporal disaggregation. All three methods track stable periods similarly, but differ around abrupt changes. OptDist underestimates peaks, and GR responds late and carries its correction into the decline. LTV-GPT responds more promptly and returns toward the observed mean after each peak. The advantage in this interval is concentrated around sharp value changes; the plot does not summarize average daily performance across time.
\par
\end{samepage}

\newpage


\section{Conclusion}
\label{sec:conclusion}

LTV-GPT reframes LTV prediction as future value-trajectory generation, deriving cumulative LTV at any horizon within a configured prediction window. OPT preserves numerical order under discretization, DARL mitigates teacher-forcing exposure bias, and AVG reduces sensitivity to within-block purchase-timing shifts. Across one public and two industrial datasets, LTV-GPT accurately matches aggregate LTV and achieves the strongest overall balance of user-level accuracy and ranking among the evaluated methods. Ablation, capacity, and backbone studies attribute these gains to its task-specific designs, supporting value-trajectory generation as an effective alternative to horizon-specific endpoint prediction.

\begin{acks}
This work was supported by Alibaba Group through Alibaba Research Intern Program.
\end{acks}

\clearpage
\section{Ethical Considerations}
\label{sec:ethics}

The industrial datasets consist of anonymized historical transaction records from the Taobao platform. The paper reports only aggregate experimental results and does not release user-level industrial records. Their use remains subject to the platform's data-governance requirements, including access control, purpose limitation, and retention policies.

LTV estimates can affect advertising, user segmentation, and resource allocation. Using them as the sole decision criterion may systematically disadvantage users with limited purchase histories or users whose future value is difficult to observe. In deployment, LTV-GPT should therefore support rather than replace human and policy decisions. Performance should be monitored across relevant user groups and time periods, with particular attention to subgroup calibration, distribution shift, and feedback loops created by downstream interventions. The model should not be used to infer sensitive personal attributes or to deny essential services.

\bibliographystyle{ACM-Reference-Format}
\bibliography{references}

\end{document}